\documentclass[a4paper,UKenglish,cleveref, autoref, thm-restate]{oasics-v2021}
\hideOASIcs

\usepackage{siunitx}
\usepackage{cite} 

\graphicspath{{graphics/}}

\title{Comparing Cost Models for Traffic Assignments: Simulation vs.\ Volume Delay Function}

\titlerunning{Comparing Cost Models for Traffic Assignments: Simulation vs.\ Volume Delay Function} 

\author{Thomas Bläsius}{Karlsruhe Institute of Technology (KIT), Germany}{thomas.blaesius@kit.edu}{https://orcid.org/0000-0003-2450-744X}{}
\author{Adrian Feilhauer}{Karlsruhe Institute of Technology (KIT), Germany}{adrian.feilhauer@kit.edu}{https://orcid.org/0009-0005-8728-5858}{}
\author{Julius Schömer}{Karlsruhe Institute of Technology (KIT), Germany}{}{}{}

\authorrunning{T. Bl\"asius, A. Feilhauer, J. Sch\"omer} 

\Copyright{Thomas Bläsius, Adrian Feilhauer, Julius Schömer} 



\category{} 

\relatedversion{} 

\acknowledgements{This paper was created in the “Country 2 City - Bridge” project of the „German Center for Future Mobility“, which is funded by the German Federal Ministry for Digital and Transport.}

\nolinenumbers

\begin{document}
	\maketitle
	
	\begin{abstract}
		When assessing the quality of traffic assignments, there is a trade-off between accuracy and computational efficiency of the used cost model.
		On the accurate-but-slow end of the spectrum are detailed models simulating the behavior of traffic participants and their interactions on individual lanes and intersections.
		On the fast-but-coarse end lie function-based approaches, like the commonly used BPR function, that determine edge traversal costs only based on the total traffic flow on this edge.
		Systems like MATSim lie between these extremes: MATSim is still a simulation modeling effects like time dependency and spillback, but it abstracts away details like braking behavior to allow simulating city-scale scenarios.
		With this paper, we deepen the understanding of the accuracy--efficiency trade-off in the higher-efficiency range.
		We specifically compare the cost models MATSim and BPR, focusing on understanding the impact of time dependency and spillback, which are only modeled in the simulation-based MATSim approach but ignored in the function-based BPR approach.
		
		For this, we compare different traffic assignments on a city-wide scenario, representing the morning rush hour of Stuttgart with $\SI{250}{k}$ travelers on a graph with $\SI{135}{k}$ vertices.
		For pairs of traffic assignments, we find that BPR and the cost model of MATSim often agree on which assignment is cheaper.
		This is particularly true for pairs of traffic assignments computed by the same algorithm.
		This suggests that the coarser BPR cost model can be a good proxy for the more detailed cost model of MATSim when optimizing traffic assignments.
		For pairs of traffic assignments where BPR and MATSim disagree, we additionally provide a detailed analysis.
		It in particular shows that the discrepancy does not come from BPR being a badly chosen cost function but from fundamental differences between a function-based model disregarding time dependency and spillback compared to a more detailed simulation-based model.
	\end{abstract}
	
\section{Introduction}

Many algorithmic problems in transportation science are roughly of the following shape: Compute something (e.g., a transportation network, an assignment of vehicles to routes, an assignment of passengers to self-driving vehicles) such that the total travel time is minimized.
The difficulty of the resulting algorithmic problem not only depends on what the something is that should be computed, but also on what it means to minimize the travel time.
In the classical graph-theoretic setting, every edge is assigned a cost representing the time it takes to traverse the edge and then the total travel time is just the sum of these costs over all used edges.
While this is a simple way of formalizing travel time, it is overly simplistic as it completely disregards how different traffic participants affect each other.
A simple way to include congestion in the model is to let the cost of an edge depend on the number of vehicles using it.
To make this more precise, assume we are given a graph together with traveler demand given as origin-destination pairs.
How this demand is satisfied is specified by a \emph{traffic assignment}, which maps each vehicle to the path it travels.
Then, for every edge~$e$, the \emph{flow} on $e$ is the number of paths in the traffic assignment containing $e$.
The cost of $e$ is a function depending on the flow on $e$ and the total travel time is just the sum of the costs of all paths in the assignment.
This kind of function is called a \emph{volume delay function} and we refer to the model as \emph{function-based}.
The remaining degree of freedom for this kind of model is the choice of the cost functions for the edges.
A common choice here (see e.g., \cite{zhang2019analytical, buchhold2019real, gao2020multi, kucharski2017estimating}) is the so-called BPR function, named for its introduction by the Bureau of Public Roads~\cite{united1964traffic}.

While a function-based cost model takes congestion into account, it still disregards other traffic effects; most notably time dependency and spillback.
Concerning time dependency, observe that in the above notion of function-based model, the flow on each edge is independent of the time.
Thus, if a path of the traffic assignment contains an edge $e$, the corresponding vehicle increases the flow on $e$ during the whole considered time window.
Intuitively, this can be a reasonable approximation if the considered time window is sufficiently small to make the load on each edge roughly uniform over time (e.g., when just considering the rush hour).
However, it still disregards the fact that vehicles traversing the same edge at different times in reality do not directly influence each others travel time.
Concerning spillback, note that the function-based model considers edges individually.
This disregards the effect that highly congested edges can lead to additional congestion on nearby edges.

This is where tools like MATSim~\cite{balmer2009matsim, w2016multi} or VISUM~\cite{PTVVisum2025} come into play that simulate individual vehicles.
As a result, these models are time dependent, since each vehicle only affects congestion on the edge it is currently on.
Additionally, there are different variants for simulating spillback.
We call such models that compute the state over time on a vehicle-by-vehicle basis \emph{simulation-based}.
We note that MATSim and VISUM are larger systems with many capabilities.
In this paper, our focus lies on the cost model they provide, i.e., evaluating the cost for a given traffic assignment.
We also note that there is a large number models simulating traffic flow in various levels of detail; see \cite{Genea_traff_flow_model_jour2015} for an overview.
These detailed traffic flow models help to understand how congestion forms and propagates, which can, e.g., be used to inform less detailed systems like MATSim how to model spillback.

While a higher level of detail makes a model arguably more realistic, this comes at the cost of requiring higher computational effort.
Highly detailed traffic flow models are usually not suited to evaluate the cost of a traffic assignment in larger scenarios.
And while less detailed simulation-based models like MATSim are suited for scenarios at the scale of a city, they are clearly slower than function-based approaches.
We note that this trade-off is not only relevant when needing to evaluate the cost of an already given traffic assignment but for the problem of finding a good (or optimal) traffic assignment in the first place.
Intuitively, it seems clear that reasoning about a function-based model is easier than about a simulation-based model, e.g., computing the travel time for one of the traffic participants is trivial in a function-based model but seems difficult in a simulation-based model without running the full simulation.
Beyond this intuitive hardness, there is also strong theoretical evidence.
There are in particular many polynomial-time solvable flow problems that become NP-hard when adding time-dependence~\cite{klinz2004minimum, hall2007multicommodity, kohler2009traffic, hu1964minimum, kohler2005flows, blasius2023dynamic}.
To give a concrete example, computing a traffic assignment that has minimum cost with respect to the function-based model essentially boils down to solving a minimum cost flow problem, which -- without time dependency -- can be done in polynomial time for convex cost functions~\cite{hu1964minimum}.
On the other hand, introducing time dependency makes the above flow problem NP-hard~\cite{kohler2005flows}.
From a more practical perspective, when using BPR, one can compute an equilibrium traffic assignment (i.e., one where no traffic participant can improve their path) for an entire metropolitan area within seconds~\cite{buchhold2019real}.

Having a plethora of models to choose from naturally raises the question of how they compare and how much accuracy is lost when choosing a more efficient model.
It is thus not surprising, that there are multiple studies comparing different models~\cite{pikatkowski2013comparison, nie2005comparative, lu2018probabilistic, chen2024simulation, storani2021analysis}.
However, many of these existing studies compare simulation-based traffic flow models with a focus on local effects on individual roads and intersections.
To the best of our knowledge, there is no study with a focus on the difference between simulation-based and function-based cost models for large scale traffic assignments.
As mentioned above, this distinction between different cost models is quite important from an algorithmic perspective.
If, hypothetically, for every relevant pair of traffic assignments, the function-based and simulation-based cost models agree on which is cheaper, then there is no need to solve the harder problem variant when determining which assignment is best.

This motivates the main research question of this paper: When engineering algorithms for problems where the solution quality boils down to the cost of a traffic assignment, is it a reasonable simplification to use a function-based cost model based on BPR over a MATSim simulation?
Non-surprisingly, we cannot give a conclusive yes-or-no answer to this question, as it remains a trade-off.
However, we believe that it is valuable to initiate this line of research and that this paper provides first valuable insights towards better understanding this trade-off, enabling more informed decisions.

\subparagraph{Methodology \& Results.}

We consider a set of traffic assignments for the morning rush hour of Stuttgart with \SI{250}{k} travelers on a graph with \SI{135}{k} vertices.
We compare the resulting overall travel times when using a BPR cost model with those resulting from MATSim simulations (with different spillback variants).
For this, we do not directly compare the absolute values of the BPR and MATSim cost models for a single traffic assignment.
Instead, we consider whether the BPR and MATSim agree for pairs of traffic assignments.
A pair of traffic assignments is a \emph{concordant pair} if BPR and MATSim agree on which has the lower travel time.
Otherwise, it is a \emph{discordant pair}.
As such, concordant pairs support positive correlation between the two evaluation models and discordant pairs indicate negative correlation.

The traffic assignments we consider are (mostly) obtained from algorithms that iteratively optimize BPR or MATSim costs.
We observe that most pairs of traffic assignments computed by one algorithm form concordant pairs, leading to a strong positive Spearman correlation.
This provides evidence that an algorithm aiming to decrease the BPR cost likely also improves the MATSim cost and vice versa.
This indicates that the much simpler function-based BPR model is a decent proxy for the MATSim simulation.
When also considering pairs of traffic assignments computed by different algorithms, the number of discordant pairs increases but the overall Spearman correlation remains positive.
This can be seen as a weak version of Simpson's paradox~\cite{simpson1951interpretation}.
In Simpson's paradox, one has positive correlation within groups but negative correlation when combining the groups into one dataset.
Here, we have positive correlation in both settings but it is weaker when combining the groups.
This pattern of overall concordant pairs with some discordant pairs between assignments computed by different algorithms indicates that there remains a trade-off and that opting for the simpler BPR model can forfeit some potential for additional improvement that is only apparent in the simulation-based MATSim model.

For the discordant pairs, we raise the question of whether this is just an effect of specifically choosing BPR as the volume delay function for the function-based cost model.
In other words: Are the discordant pairs a consequence of BPR being a flawed cost function or do they emerge due to fundamental limitations of function-based cost models that disregard time dependency and spillback effects?
To study this, we consider discordant pairs of traffic assignments and compare not only how the total cost changes but also how the cost on individual edges behaves.
Interestingly, for individual edges, BPR and MATSim almost always agree whether going from one traffic assignment to another increases or decreases the cost.
However, BPR and MATSim disagree on the magnitude of increase or decrease, which leads to a disagreement on the sum.
Besides being generally interesting, this detailed investigation on the level of individual edges lets us negatively answer the above question of whether the discordant pairs come from flaws in the BPR function.
Our argument basically boils down to the following: Choosing a better cost function than BPR would require to, at the same time, increase and decrease the derivative for certain flow values, which is clearly not possible.
We believe that this provides some evidence for BPR being a good cost function for a function-based model.
Moreover, it shows that there are fundamental differences between the function-based and the simulation-based models that cannot be compensated by only changing the volume delay function of the function-based model without taking time dependency and spillback effects into account.
We summarize our main insights as follows.

\begin{itemize}
\item For most pairs of traffic assignments, the BPR and MATSim cost models agree which is cheaper.
  This is especially true for assignments produced by the same algorithm, indicating that the simpler function-based cost model is a reasonable choice when optimizing traffic assignments.
\item On pairs of traffic assignments where BPR and MATSim disagree, they still agree on which edges the cost increases or decreases, while only disagreeing on the magnitude.
\item The differences between BPR and MATSim do not come from the specific choice of the BPR function, but from the fundamental difference between the function-based and simulation-based models of (not) handling time dependency and spillback.
\end{itemize}

	\section{Cost Models}
	\label{sec:eval_methods}
  Here we describe the function- and simulation-based cost models we compare.
  For the function-based cost model, we use BPR as volume delay function.
  The BPR function is parameterized and we use two parameter settings; one from the literature and one tuned to our demand data.
  As simulation-based cost model, we use MATSim.
  MATSim offers three traffic dynamics models: \emph{queue}, \emph{withHoles}, and \emph{kinematicWaves}.
  In preliminary experiments, the former two turned out to be very similar, which is why we only report experiments for the two variants queue and kinematicWaves.
  Below, we provide more details for these cost models.
  
	\subsection{The BPR Function}
  The BPR function~\cite{united1964traffic} has for each edge $e$ a freeflow travel time $\text{dist}_e$, denoting how much time traversing the edge takes when there is no traffic.
  Additionally, there is a capacity~$c_e$, denoting how fast increased traffic causes congestion via a soft limit of how many vehicles should be able to use the edge.
  We refer to the quotient of traffic flow over capacity as \emph{edge utilization}.
  As BPR is a time-independent model, $\text{dist}_e$ and $c_e$ are constant for each edge $e$, and, as we are working on a time interval of one hour, they can be interpreted as flow rate and capacity in vehicles per hour.
	Given a traffic assignment, specifying the traffic flow~$f_e$ for each edge $e$, BPR defines the resulting travel time on $e$ as
	\begin{equation*}
		\text{tt}_\text{BPR}(e)=\text{dist}_e\left(1+\alpha\left(\frac{f_e}{c_e}\right)^\beta\right).
	\end{equation*}
	We consider the parameters $\alpha=1$ and $\beta=2$ as used by  Buchold, Sanders, and Wagner~\cite{buchhold2019real}, and parameters $\alpha=2.1$ and $\beta=4.6$, which is the result of tuning them to our demand data as discussed in Section~\ref{sec:parameter_tuning}.
	BPR travel time is close to the freeflow travel time for low traffic flow, but increases with exponent $\beta$ as the edge utilization grows to account for increasing congestion.
	Usually, traffic flow is expected to not exceed capacity much, so the BPR function is meant to provide accurate evaluations for edge utilization not much larger than $1$.
	
	\subsection{MATSim's Traffic Simulation}
  \label{sec:mats-traff-simul}
	MATSim (we use version 2024.0) is a simulation-based model to simulate traffic behavior and demand~\cite{balmer2009matsim, w2016multi}.
	It provides more functionality regarding demand generation and changes, but we only use the mobility simulation QSim of MATSim.
	QSim itself also provides capabilities that go beyond a cost model, e.g., updating a traffic assignment (see Section~\ref{sec:traffic_assignments}).
	However, we configure QSim to only serve as a cost model, by disabling the computation of new paths.
 
	MATSim uses a queuing model to simulate traffic.
	In a queuing model, all agents can travel at freeflow speed unless traffic on the edge exceeds capacity.
	When the capacity of an edge is exceeded during simulation, agents will queue up to enter it at the previous edge's end until there is free capacity for them to enter.
	There are two different such capacity constraints~\cite{cetin2003large}.
	The first is the flow capacity, which is specified for each edge in the network file the same as for BPR.
	It governs how many vehicles can exit the edge per hour at an evenly spaced pace.
	The second factor here is storage capacity, which is implicitly specified in the network file by the length and lane count of the edge and a default vehicle length of $\SI{7.5}{m}$.
	It specifies how many vehicles can fit on that edge and will prevent more vehicles from entering if this storage capacity is exceeded.
	With this, MATSim simulates spillback of congestion between edges.
	
	Overall, delay in MATSim is only caused by waiting at the end of an edge for the ability to enter the next edge.
	Thus, congestion only starts building at intersections and can propagate back from there.
	
	On top of this basic \emph{queue} mobility simulation, there are two additional traffic dynamics, which seek to address the unrealistic behaviors caused by traffic always moving over the edge at freeflow speed, even when it is fully congested.
	In the \emph{withHoles} variant, the vehicles advance one by one, starting at the front of the queue.
	This effectively moves a gap back through the congestion, which only allows a new vehicle to enter, when this so-called hole reaches the upstream end of the edge.
	Adding more complexity, the mode \emph{kinematicWaves}~\cite{flotterod2016queueing} also restricts inflow based on a fundamental diagram to model kinematic waves as introduced by the LWR model~\cite{lighthill1955kinematic, richards1956shock} (Looking at the code, we are not convinced that the current implementation of MATSim actually implements kinematicWaves exactly as described in~\cite{flotterod2016queueing}. Nonetheless, the present implementation provides an interesting variant inspired by LWR~\cite{lighthill1955kinematic, richards1956shock}.).
	This results in the flow rate of vehicles entering the edge reducing as traffic increases, even before full congestion is reached.
  As mentioned above, the withHoles variant led to only minor differences in our experiments compared to the basic queue variant, which is why we only consider queue and kinematicWaves in the following.
  
  For other MATSim settings we use default options.
  In particular, this means we use FIFO link dynamics, since all our vehicles are cars of the same type, so the overtaking behavior of \emph{passingQ} and the ability of smaller vehicles to avoid full congestion with \emph{seepageQ} are not relevant for our simulations.
  For node transition logic, default behavior processes incoming links one after another with \emph{emptyBufferAfterBuffer}, using random link order with \emph{RandomDistribution}, and nodes do not block completely only because one outgoing link is congested with \emph{dontBlockNode}.
	
	\section{Traffic Assignments}
	\label{sec:traffic_assignments}
	A traffic assignment is a mapping of each traveler to a path connecting that traveler's origin with their destination.
  Here we describe how we obtain different traffic assignments for which we can then compare the MATSim and BPR cost models.
  We want to note that the goal of this paper is not to compare different traffic assignment algorithms.
  The algorithms described in this section are just a means to the end of getting a diverse set of traffic assignments.

  Most of the algorithms described below follow some iterative scheme, starting with an initial assignment and improving it subsequently.
  By also using intermediate results, these algorithms provide a sequence of traffic assignments rather than just one.
	
	\subsection{Best Response Assignments}
	The assignments here are based on optimizing cost under function-based cost models in different ways.
	There are two common goals for this optimization.
	\emph{System optima (SO)} optimize the total cost over all travelers, while \emph{user equilibria (UE)} optimize the cost for each individual traveler in a way where no traveler can improve their cost unless others also change their paths.
	Since travelers are usually considered as selfish in their route choices, we focus mostly on user equilibria.
	In addition to the BPR function discussed above, we also consider \emph{synergistic traffic assignment}~(STA)~\cite{blasius2025synergistic}, which uses a decreasing cost function to find routes with high sharing potential.
	Further, we consider \emph{stochastic user equilibria (SUE)}, which try to capture differences in how individual travelers view the network's cost by randomly perturbing edge costs for some portion of the travelers~\cite{sheffi1982algorithm, prashker2000some}.
	
	\emph{Best response} is a common strategy to find user equilibria.
	There, every traveler picks their best path, then costs are evaluated which form the basis for the path selection of the next round.
	If this process converges, a user equilibrium is found.
	However, this process does not always converge in its basic variant, so for all settings except for STA, we use slightly different algorithms to approach the user equilibrium.
	
	For the BPR cost function, we use a Frank-Wolfe~\cite{frank1956algorithm} based optimization process as described and implemented by Buchold, Sanders, and Wagner~\cite{buchhold2019real}.
	This process also computes assignments through round-based best-response updates, but allows travelers to split their demand between different paths.
	With a slight modification, of using the marginal cost function, rather than the individual cost function, we compute system optima with the same approach.
	These potentially split paths then need to be discretized, so that each traveler uses only one path, to allow MATSim evaluation.
	We consider two discretizations, first we use \emph{all-or-nothing (aon) paths}, which are used internally by the Frank-Wolfe algorithm and consist of the cheapest path under the current network load.
	To better capture the splitting of demand across different paths, we also consider \emph{majority paths}, which for each traveler consist of the path where it routed most of its split demand in the sense that the flow over the edge with the lowest flow is maximized.
	We compute user equilibria and system optima for the tuned parameters of $\alpha=2.1,\ \beta=4.6$.
	Additionally we compute user equilibria for the original parameters of $\alpha=1,\ \beta=2$ used on the same data by Buchold, Sanders, and Wagner~\cite{buchhold2019real}.
	
	For the SUE assignments, we use an implementation by Bagchi and Boyles~\cite{bagchi2026spectral}, which computes a version of SUE for a limited candidate set of paths, exploiting the Jacobian of the logit mapping to use a Newton-based solving strategy.
	This provides an BPR-based SUE assignment with our tuned parameters $\alpha=2.1,\ \beta=4.6$ and the assignments of earlier iterations of the assignment process.
	
	\subsection{MATSim-Based Assignments}
	MATSim can not only be used to evaluate given assignments, but also provides its own way to compute an assignment.
	This consists of a strategy similar to best response, which also starts with the shortest paths under freeflow costs and iteratively improves on them.
	But instead of computing the fastest path for every agent each iteration, a pool of promising paths is kept and only for some agents (ten percent per default) new paths are computed.
	For all other agents, the best path of its pool under the current traffic conditions is selected.
	The assignment process ends after a fixed number of iterations.
	We compute these assignments for each traffic dynamic over 10 rounds of improvement, which together with the initial assignment results in 11 assignments.
	This choice of 10 rounds aligns with default settings and the experiments show significantly smaller changes between the last iterations.
	This suggests that the final iterations are close to a converged state of a user equilibrium.
  
  As when using MATSim as a cost model (Section~\ref{sec:mats-traff-simul}), we can choose between queue, withHoles, and kinematicWaves, yielding three different assignment algorithms, each producing the above mentioned 11 assignments.
  
	\subsection{Other Assignment Strategies}
	Paths under freeflow costs are already considered as the initial iteration for the best response assignment schemes above.
	In a similar manner, we can consider shortest paths not under the costs of the edges, but only considering the number of edges used.
	This effectively treats every edge as having unit cost and the resulting assignment, where every traveler takes the path with the least edges is called \emph{unit distance} assignment. 
	
	Additionally, we consider a less structured approach than SUE to model differing preferences and incomplete knowledge of travelers, where travelers choose a path they used in a random round of the assignment process.
	We call this \emph{random mix} and consider these assignments with five different seeds for the tuned BPR UE assignment process in both reconstruction methods.
	It would be possible to also generate random mix assignments for the other processes, but random mix does not introduce new paths and their evaluation does not produce novel results, so we only consider this mixing of already generated paths for these two settings.
	
	Table~\ref{tab:assignments} lists all assignments described in this section as an overview.
	
	\begin{table}
\setlength{\tabcolsep}{6pt}
\begin{tabular}{l l l l}
	Model type & Variant & \parbox[t]{1.5cm}{Optimization criterion} & Computed by \vspace{3pt}\\ \hline
	BPR & $\alpha=2.1, \beta=4.6$, aon & UE & Frank-Wolfe~\cite{frank1956algorithm, buchhold2019real} \\
	BPR & $\alpha=2.1, \beta=4.6$, majority & UE & Frank-Wolfe~\cite{frank1956algorithm, buchhold2019real} \\
	BPR & $\alpha=1, \beta=2$, aon & UE & Frank-Wolfe~\cite{frank1956algorithm, buchhold2019real} \\
	BPR & $\alpha=1, \beta=2$, majority & UE & Frank-Wolfe~\cite{frank1956algorithm, buchhold2019real} \\
	BPR & $\alpha=2.1, \beta=4.6$, aon & SO & Frank-Wolfe~\cite{frank1956algorithm, buchhold2019real} \\
	BPR & $\alpha=2.1, \beta=4.6$, majority & SO & Frank-Wolfe~\cite{frank1956algorithm, buchhold2019real} \\
	BPR & $\alpha=2.1, \beta=4.6$; + error & SUE & Newton-based~\cite{bagchi2026spectral}\\
	STA & $r=0$ & UE & best response~\cite{blasius2025synergistic}\\
	MATSim & queue & UE & MATSim~\cite{w2016multi} \\
	MATSim & withHoles & UE & MATSim~\cite{w2016multi} \\
	MATSim & kinematicWaves & UE & MATSim~\cite{w2016multi} \\
	BPR & $\alpha=2.1, \beta=4.6$, aon + rnd-mix & UE rnd-mix & random individual paths \\
	BPR & $\alpha=2.1, \beta=4.6$, majority + rnd-mix & UE rnd-mix & random individual paths \\
	unit distance & -- & UE & shortest paths
\end{tabular}
	\caption{Overview of used assignments.}
	\label{tab:assignments}
	\end{table}
	
	\section{Results}
	\label{sec:results}
	The main question we are trying to answer here is to what level the evaluation of traffic situations by the BPR function agrees with that of the MATSim simulation on a network wide scale.
	For this we compare pairs of the traffic assignments given in Section~\ref{sec:traffic_assignments} by their evaluation in BPR and MATSim as described in Section~\ref{sec:eval_methods}.
	This shows how common concordant pairs are and when pairs of assignments are discordant.
	
	\subparagraph{Network and Traffic Demand}
	All experiments are done on a network with accompanying traffic demand representing the region around the city of Stuttgart.
	It consists of $\num{134663}$ vertices and $\num{307759}$ directed edges.
	Traffic demand -- consisting of origin, destination and departure time for each traveler -- represents the morning rush hour during which the load on the network is heaviest and should show most interesting congestion effects.
	It models journeys of $\num{248431}$ agents~\cite{schlaich2011verkehrsmodellierung, buchhold2019real}.
	
	\subparagraph{Evaluated Metrics}
	BPR reports a travel time for each vehicle on each edge, which can be used for evaluation immediately.
	In MATSim, different vehicles can take different amounts of time to traverse the same edge due to time dependency of the simulation.
	Thus, we look at all events to extract travel times of all vehicles on an edge and set the travel time of that edge to be the average of these measurements.
	The cost of an edge is then defined as its travel time multiplied with the number of vehicles using that edge.
	During evaluation, we usually focus on the sum of costs of all edges, which also is the total travel time of all vehicles.
	For some in-depth analysis we also compare the resulting congestion on an edge-by-edge basis.
	All costs are reported in units of $\SI{0.1}{sec}$, since that is the resolution of travel times in our network.
	
\begin{figure}
		\centering
			\includegraphics[scale=.55]{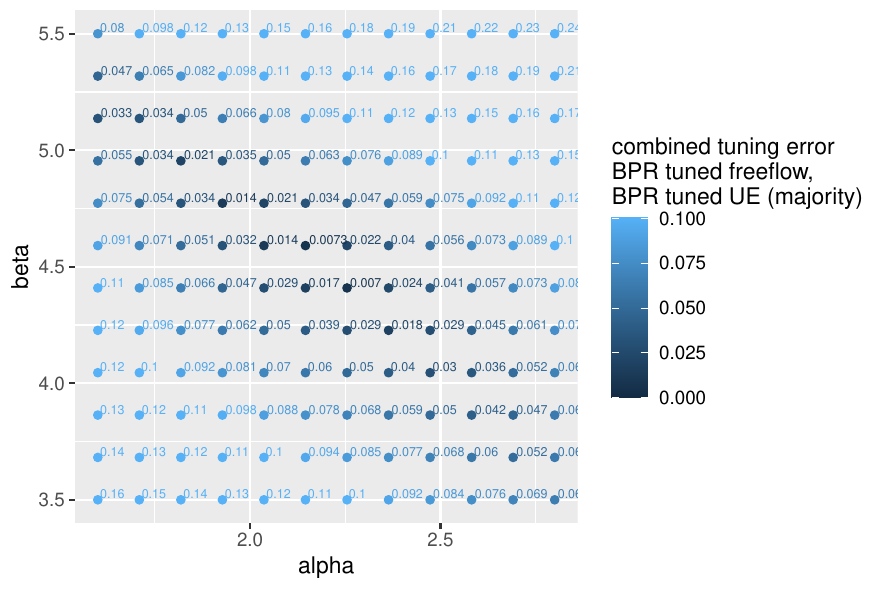} 
			\includegraphics[scale=.55]{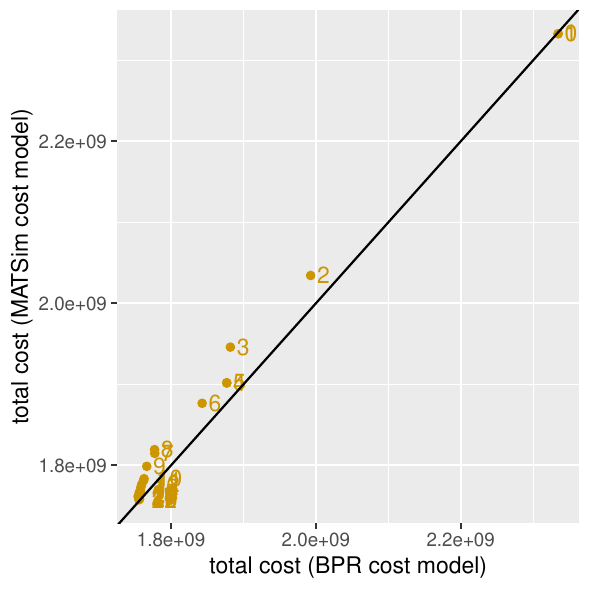}
		\caption{Visualization of the tuning process for BPR parameters. The left plot shows a grid of different parameter values displaying the combined tuning error for freeflow and BPR UE assignments using final parameters $\alpha=2.1, \beta=4.6$. The tuning error is the quotient of MATSim and BPR evaluation. The plot on the right shows the total cost of all tuned BPR UE assignments in both evaluation cost models with a line where both evaluations are equal, which is the target for this tuning process for for freeflow and equilibrium assignments.}
		\label{fig:bpr_parameter_tuning_grid_combined_ff_ue}
	\end{figure}

	\subparagraph{BPR Parameter Tuning}
	\label{sec:parameter_tuning}
	We note that the exact parameters do not significantly affect the qualitative results here, using the default parameters of $\alpha=1, \beta=2$ during initial work, produced very similar results.
	But for the results presented here, we nonetheless tune the parameters to improve quantitative comparability between the evaluation results of BPR and MATSim, which can help in interpreting results.
	The goal of this tuning process is to find parameters for which both MATSim and BPR evaluation report coinciding cost for freeflow and BPR equilibrium assignments.
	For MATSim, we tune against the basic QSim configuration queue.
	Different assignments are evaluated differently by the evaluation models, we choose to target similar overall travel times for both the freeflow assignment and the BPR user equilibrium, using the more stable majority paths reconstruction.
	For both these assignments we compute evaluations under a grid of different BPR parameters and take the fraction of the MATSim evaluation over the resulting BPR evaluation.
	If both evaluations agree completely, this quotient would be $1$, so the absolute difference to $1$ can be seen as the relative error in fitting parameters, which we refer to as \emph{tuning error}.
	We iteratively reduce the sum of this tuning error for the freeflow and equilibrium assignments using a form of gradient descent, computing tuning errors for given parameters and then adapting parameters to the least combined tuning error.
	For these new assignments we repeat the tuning process, until in the fourth evaluation, it produces lowest error for the already selected parameters, as can be seen in Figure~\ref{fig:bpr_parameter_tuning_grid_combined_ff_ue} on the left.
	The resulting parameters, which we use for all BPR evaluation and most BPR-based assignments are $\alpha=2.1$ and $\beta=4.6$.

	\subsection{Comparison of Total Costs}
\begin{figure}
		\centering
		\includegraphics[scale=.58]{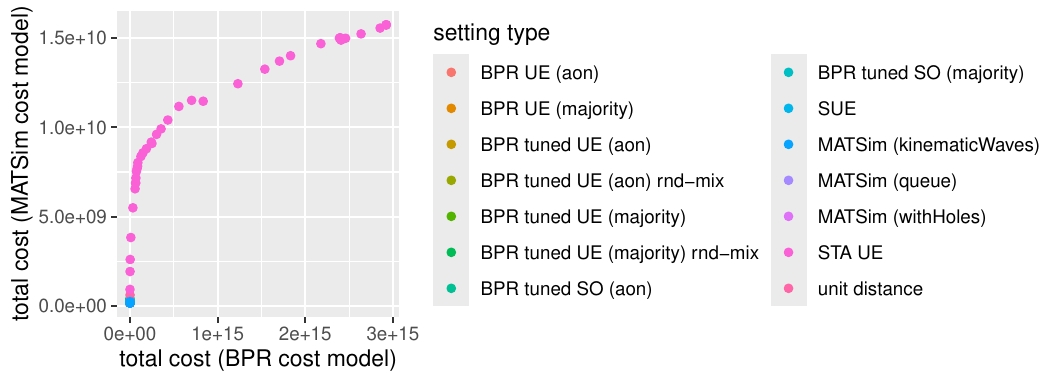}
		\includegraphics[scale=.58]{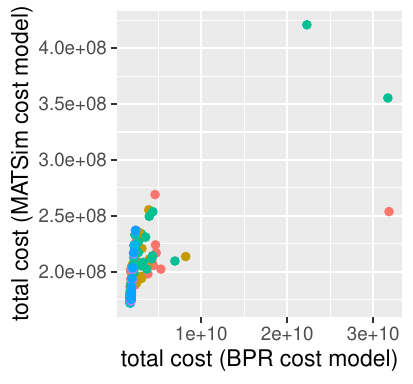}
		\includegraphics[scale=.58]{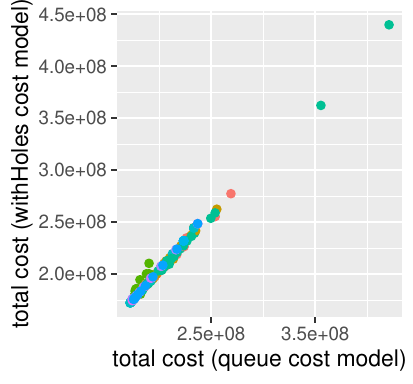}
		\includegraphics[scale=.58]{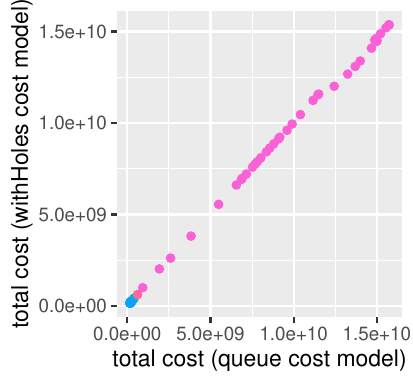}
		\caption{The top plot compares all assignments in MATSim queue and BPR evaluation showing positive correlation for the highly congested assignments. Like in the lower left plot, where there are no STA and unit dist assignments, but still all-or-nothing reconstructions, outliers and extreme values make details with the other assignments hard to see. The lower middle and right plot compare queue to withHoles evaluation and show that these evaluation models perform extremely similar.}
		\label{fig:reason_for_benevolent_no_wH}
	\end{figure}

	In the top plot of Figure~\ref{fig:reason_for_benevolent_no_wH} we see a comparison of BPR and MATSim using queue evaluations (here kinematicWaves and withHoles evaluations looks qualitatively the same as the shown queue evaluation).
  	There, every traffic assignment is visualized as a point and its position on x and y-axis are given by the cost of that assignment in the evaluation by the tool indicated at the axis.
  	The color of each point indicates by which setting it was generated.
	Overall, most pairs of assignments seen here are concordant, but STA based assignments and unit distance assignments produce extreme congestion, effectively hiding effects happening for the other assignments.
	A similar hiding effect to a lesser extend occurs with all-or-nothing reconstructions, which are very prone to noise and produce some extreme outliers.
	Thus, we only focus on the remaining assignments for the rest of this evaluation.
	We also only compare queue and kinematicWaves configurations for MATSim evaluation omitting withHoles, since queue and withHoles perform practically identically as can be seen in the two right plots in Figure~\ref{fig:reason_for_benevolent_no_wH}.
	
\begin{figure}
		\centering
		\includegraphics[scale=.56]{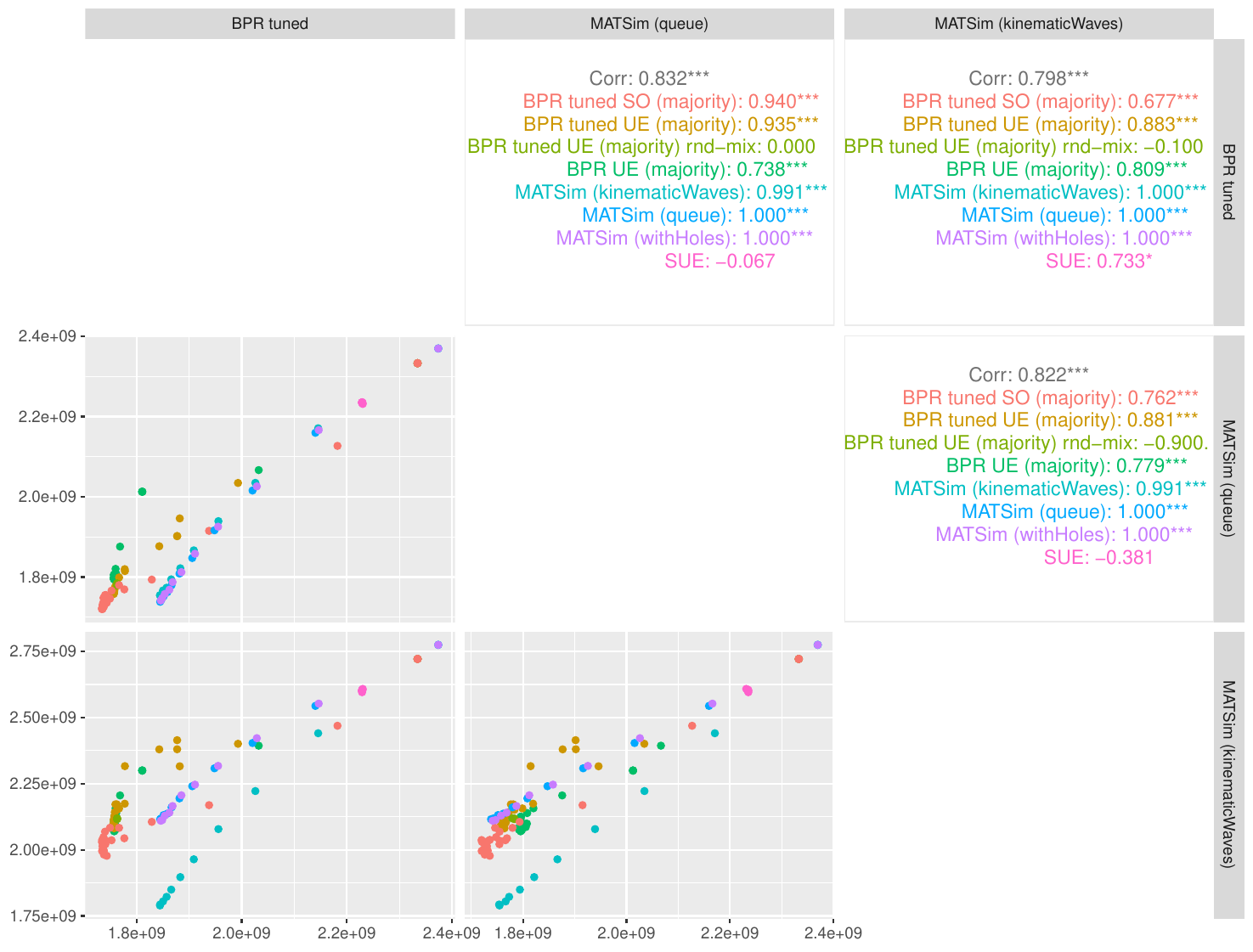}
		\caption{Visualization of accumulated costs of assignments under different evaluation models. Each point represents a traffic assignment with colors indicating the setting it belongs to, so points of the same color belong to different iterations of the same setting. The Spearman correlation values for all points and for only points of one assignment strategy are given in the upper right, with stars denoting significance ($^{.}:p<0.10, ^{*}: p<0.05, ^{**}: p<0.01, ^{***}: p<0.001$).}
		\label{fig:benevolent_correlations_spearman_noWH}
	\end{figure}

	The results of the evaluation of the remaining assignments for BPR as well as queue and kinematicWaves QSim configurations for MATSim plotted against each other evaluation method can be seen in Figure~\ref{fig:benevolent_correlations_spearman_noWH}.
	The left plots compare BPR against the MATSim evaluations and the right plot compares the two MATSim configurations against each other, as indicated by the axis labels on the edge of the grid.
  The upper right of the plot grid shows the Spearman correlation for the points in the plots, black gives the overall correlation and the colors provide correlation only between assignments of the same setting.
	
	Both MATSim configurations show fairly high positive correlation.
	The correlation between MATSim and BPR is lower, since pairs of assignments generated by different settings can be discordant.
	This changes, when only considering assignments of a single setting type, ignoring random mix assignments and SUE assignments, which are too close together to be meaningfully compared, pairs of assignments generated by the same setting are almost always concordant.
	This suggests that for iterative improvement processes to compute an assignment, the exact evaluation used is not as relevant.
	But different assignment processes can generate different structures in traffic, which then can lead to evaluations differing on whether there is improvement when comparing assignments of different setting types.
	
	When comparing absolute costs between the different evaluation methods, we see that mostly each evaluation tool rates the assignments created with the same underlying traffic model the best.
	This is most expressed for BPR and kinematicWaves, while queue evaluation reports only marginal differences between the different MATSim based assignments.
	To avoid confusion, we note that the system optimum reconstructions, by a small margin, are not the best BPR evaluated assignment.
	This is because the Frank-Wolfe assignment process allows splitting a travelers demand across multiple paths and the reconstruction transforms the assignment so that each traveler uses exactly one path, at which point the original optimality no longer holds.
	We further note that the final iterations of all settings produce similar MATSim costs, and for evaluation with kinematicWaves, the most notable difference is between the final kinematicWaves assignment and all other settings' final assignments, rather than between MATSim- and BPR-based assignments.
	So for the final assignments, the choice of QSim configuration is more important for the perceived quality of the assignment than the difference between BPR and MATSim settings.
	This further supports the above observation that computing assignments iteratively can be done using BPR evaluation without incurring large differences in solution quality to MATSim based evaluation.
	
	\subsection{Inter-Setting Differences}
	As observed in the previous section, assignments generated by the same setting show strong positive correlation between MATSim and BPR evaluation, but comparing assignments generated by different settings can sometimes result in discordant pairs of assignments.
	The main question of this section is what factors are responsible for these differences in evaluation.
	Since evaluations with the different QSim configurations produce very similar results for the comparisons done in this section, we only show evaluations using queue for MATSim.
	
	By nature of the evaluation models, there are two main aspects that can cause such negative correlation between the two models.
	First, it is possible that the function used by the BPR evaluation does not match the behavior shown by MATSim simulations, even on an isolated edge by edge level.
	Second, MATSim introduces simulation-based effects not considered by the simple function based approach of BPR, which may impact results.
	These effects are mainly time dependency and local propagation of congestion via spillback.
	
\begin{figure}
		\centering
		\includegraphics[scale=.5]{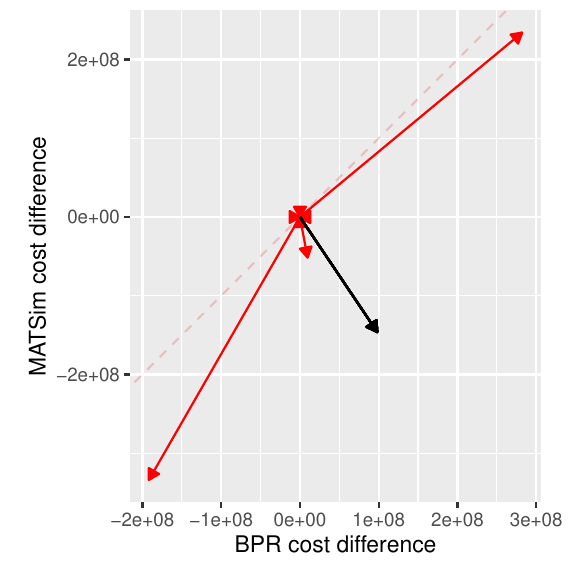}
		\includegraphics[scale=.5]{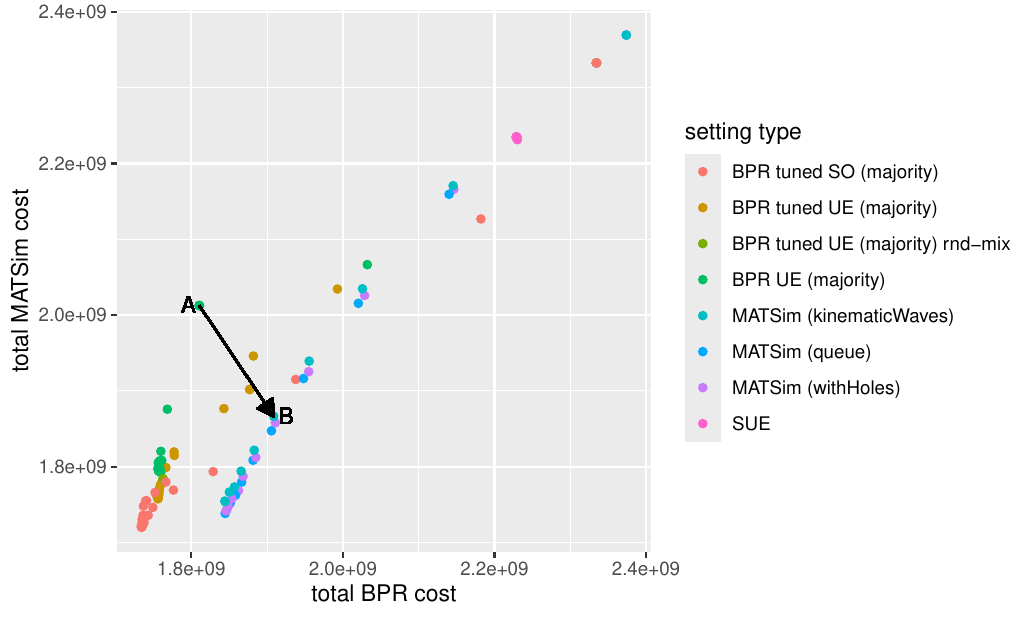}
		\caption{Comparison of cost changes in MATSim and BPR evaluation for the change from iteration $6$ of the BPR user equilibrium assignment with majority paths to iteration $4$ of the MATSim kinematicWaves assignment. Black shows overall negative correlation and red shows the sum of changes of edges grouped by cost increase or decrease in each evaluation model. The right plot shows the BPR to MATSim queue comparison of all traffic assignments again to indicate, which assignments are compared, note that the black vector in both plots is the same as it represents the same change.}
		\label{fig:diff_vectors_quadrant_binned_example}
	\end{figure}

	For determining which factors are responsible for negative correlation here, we compare pairs of assignments $A,B$, ordered so that the MATSim evaluation always shows an improvement from $A$ to $B$.
	We can think about the overall cost change between $A$ and $B$ as the sum over the cost changes for each edge.
	This cost for each edge is the product of the average travel time of a traveler on the edge and the number of travelers on the edge.
	In Figure~\ref{fig:diff_vectors_quadrant_binned_example} we can see this comparison for iteration~6 of BPR user equilibrium majority paths and iteration~4 of kinematicWaves assignment, which form a discordant pair.
	The black vector in both plots there is the resulting sum of cost changes, on the left as the sum of cost changes for each edge and on the right as the connection between the absolute costs of the evaluations.
	This view allows us to split edges by how cost evaluations in MATSim and BPR compare on a per edge basis to see how individual changes result in the overall cost change represented by the black vector.
	The left plot in Figure~\ref{fig:diff_vectors_quadrant_binned_example} groups edges by cost increases and decreases in MATSim and BPR which in the plot results in edges being grouped by quadrant of BPR difference against MATSim difference.
	So for example, the lower left vector is the result of the sum for all edges where both MATSim and BPR cost decreases from $A$ to $B$.
	
	The first thing, we can see in this comparison plot is that there are very few edges, which individually display negative correlation between MATSim and BPR evaluation.
	Furthermore, in the few cases, where there are significant cost changes on edges with negative correlation, those show much stronger MATSim cost changes, with next to no changes in BPR cost and almost all of the change being reported by MATSim, usually as a cost reduction.
	Thus, on almost all edges, BPR and MATSim agree on whether the total cost of this edge is increased or decreased. At the first glance, this might seem like a contradiction to the fact that they do not agree on the change in overall cost.
	
	The reason for the overall discordance of the pair becomes clear when we look at the positively correlated quadrants, which both contribute significantly to global cost changes.
	We can see that cost decreases and increases are not evaluated the same by MATSim and BPR.
	Instead, cost increases in the upper right quadrant are stronger for BPR than for MATSim, while the lower left quadrant shows cost decreases which are stronger for MATSim.
	In the plot this shows as an obtuse angle between the vectors representing positive correlation, which results in the sum of those vectors falling into the lower right quadrant producing the overall negative correlation.
	
\begin{figure}
		\centering
		\includegraphics[scale=.4]{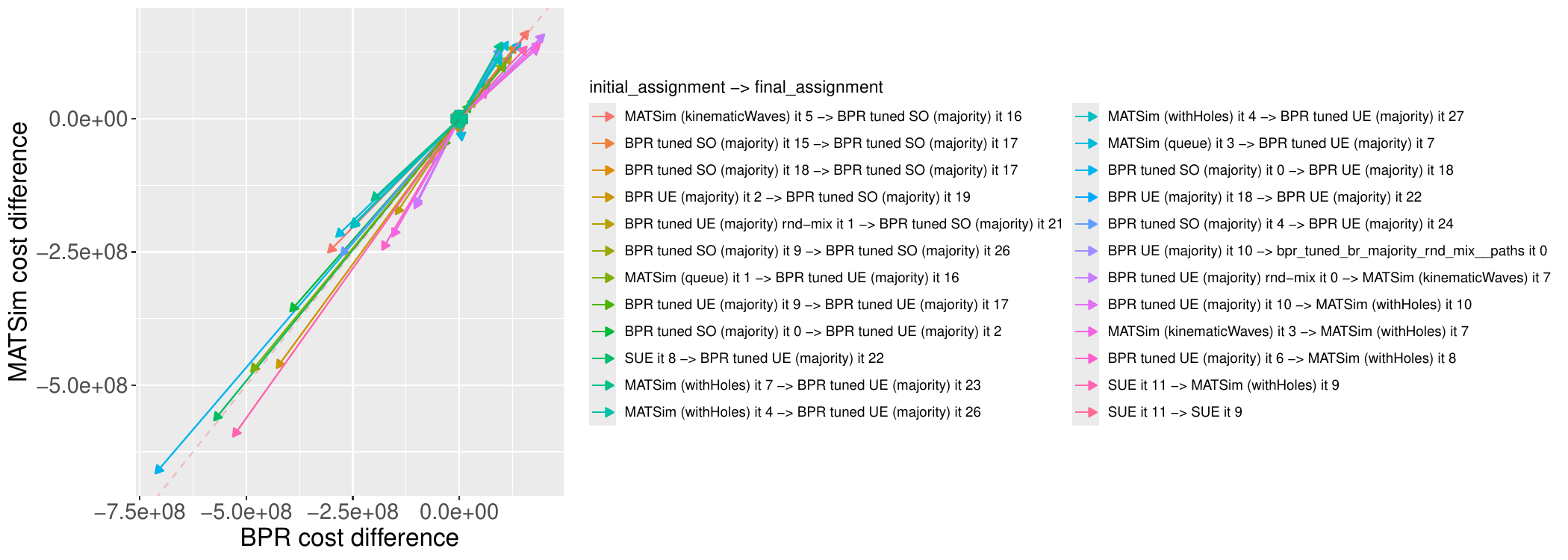}
		\caption{Cost changes per individual edge, grouped by increase or decrease in cost in MATSim and BPR evaluation for randomly selected pairs of assignments.}
		\label{fig:diff_vectors_quadrant_binned_aggregate}
	\end{figure}

	The plot in Figure~\ref{fig:diff_vectors_quadrant_binned_example} only shows a single comparison with negative correlation, so the question remains whether this behavior generalizes to other comparisons.
	For this, Figure~\ref{fig:diff_vectors_quadrant_binned_aggregate} shows the same kind of plot for a random selection of comparisons with both positive and negative correlation.
	Note that this effect of stronger MATSim cost decreases and stronger BPR cost increases can be observed for all comparisons, independent of whether the compared assignments form a concordant or a discordant pair.
	For positive correlation this leads to stronger MATSim cost decreases, but if these individual effects are strong enough, BPR cost increases will outweigh cost decreases, which results in negative correlation.
	
	We continue by examining possible causes for these differences in evaluation.
	This focuses on the two aforementioned possible reasons for differences between MATSim and BPR, a mismatch of the function used by BPR or simulation-based effects, which BPR can not consider.
	We will see more information showing that the BPR function works well and is unlikely to be responsible for negative correlation, but both time-based effects and spillback remain possible causes.
	
	\subsubsection{Function based differences}
\begin{figure}
		\centering
		\includegraphics[scale=.58]{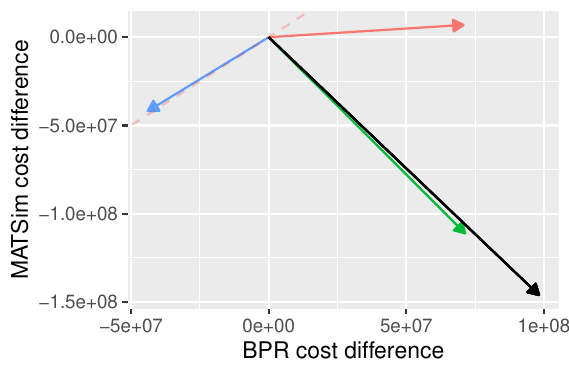}
		\includegraphics[scale=.58]{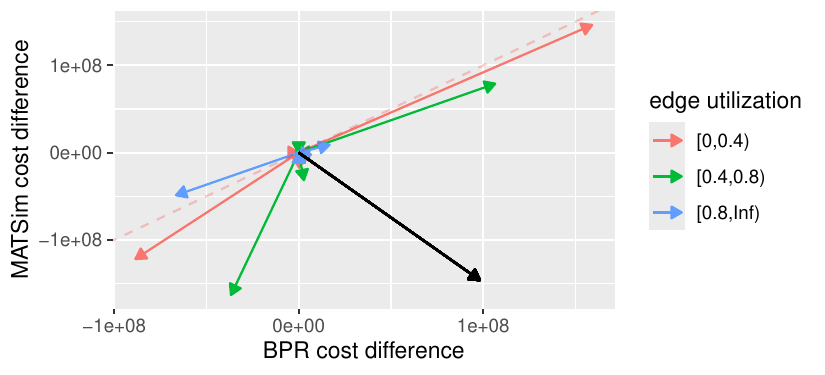}
		\caption{Changes to cost of individual edges for the comparison between iteration $6$ of BPR user equilibrium majority paths and iteration 4 of kinematicWaves assignment. The colored vectors show cost changes aggregated by edge utilization of the first assignment of this comparison, so the BPR user equilibrium assignment. The black vector shows the aggregate over all edges. The plot on the right side additionally aggregates over whether each cost model reports a cost decrease or increase.}
		\label{fig:util_binned_diff_vectors_quadrant_binned_from}
	\end{figure}

	To consider the negative correlation through the lens of a potential mismatch of the function used by BPR to MATSim's simulation results, it is helpful to further split the plots by edge utilization.
	Like above, we consider changes from assignment $A$ to $B$, ordered so that MATSim cost decreases, and consider the effects of individual edges.
	But now we group edges by their utilization in assignment $A$ as seen in Figure~\ref{fig:util_binned_diff_vectors_quadrant_binned_from} on the left.
	In this grouping by edge utilization we identify three relevant intervals of edge utilization with different behavior.
	While together high and low utilization edges would also produce slight negative correlation, we clearly see that medium utilization edges are the main contributor to negative correlation.
	
	We can further split the edges by the quadrant they fall in as shown in the right plot of Figure~\ref{fig:util_binned_diff_vectors_quadrant_binned_from}.
	There we see that the medium utilization edges by themselves show the globally observed pattern of stronger MATSim cost decreases and stronger BPR increases.
	For just the medium utilization edges, the effects are even stronger than for the global picture.
	We also see that low utilization edges show fairly balanced cost changes and experience both cost increases and decreases, while high utilization edges almost exclusively have their flow and cost reduced with the change from $A$ to $B$.
	
	Overall, medium utilization edges tend to produce the strongest imbalance in MATSim to BPR cost reduction with larger MATSim improvements.
	Combined with the balanced cost increase on low and medium utilization edges, this can cause pairs of assignments to be discordant when considering the sum of all costs in the network.
	
	Since the BPR function computes its cost based solely on the edge utilization, a different function can only change the evaluation of all edges of the same utilization in the same way.
	But medium utilization edges by themselves produce negatively correlated evaluations, so it is difficult to fix this negative correlation by a change of the function.
	Looking at individual edges, we see that edges in the lower left quadrant have stronger MATSim changes, so a new function would need to increase changes for a more balanced evaluation.
	But for edges in the upper right quadrant, a new function would need to produce weaker changes to produce similar results to MATSim.
	Together this is impossible, a new function cannot at the same time result in stronger and weaker changes for the same input edge utilization.
	
	As such, the cost function used by BPR seems to work reasonably well, when compared to MATSim evaluations and changes to it cannot be expected to fix discordant pairs for inter-setting comparisons.
	
	\subsubsection{Simulation-Based Effects: Time Dependency and Spillback}
	\label{sec:sim_effects}
	Having just seen that the function is not responsible for the negative correlation, this leaves simulation-based effects, which do not affect BPR at all.
	These aspects are time dependency and local propagation of congestion via spillback and we show here that it is plausible that they cause the negative correlation.
	Note that we expect improvements regarding simulation-based effects to happen automatically when assignments improve, since in general improvements cause less congestion which leads to less spillback, and less traffic per edge also results in fewer travelers being at the same place at the same time.
	This also applies to these effects being correlated to each other, since a reduction in congestion caused by time dependency will also reduce spillback experienced in the area.
	As such, it is difficult to distinguish between these aspects here.
	
	Looking at the edge utilization based plots in Figures~\ref{fig:util_binned_diff_vectors_quadrant_binned_from} we again note the obtuse angle between cost increases and decreases.
	This effect is strongest for medium utilization edges, which is around the utilization where congestion starts to form.
	These edges are likely to be in the most important utilization interval regarding simulation-based differences.
	After all, low utilization edges will rarely develop significant congestion and high utilization edges will be congested no matter what, so it would make sense for the exact intensity of simulation-based effects on those edges to matter less.
	
	Focusing on the positively correlated quadrants, whose changes combine to produce the negative correlation, we can see how improvements of simulation-based effects can explain the obtuse angle.
	Edges in the lower left quadrant experience little reduction in traffic, but an improved distribution of traffic over time or reduction of spillback can result in strong MATSim cost reductions.
	For cost increases in the upper right quadrant, improvements of simulation-based effects reduce the cost increase for MATSim, resulting in stronger BPR increases.
	This matches the observed behavior of the model with the stronger cost changes differing for cost decreases and increases in Figure~\ref{fig:diff_vectors_quadrant_binned_aggregate} above.
	As such, the negative correlation experienced can be explained by an overall improvement in simulation-based effects whenever the cost of the evaluated assignment decreases in the MATSim evaluation.
	
	As to which effect, spillback or time dependency is likely to be the more influential factor here, we need to consider how these effects occur.
	For spillback it is reasonable to assume that it would improve overall as the assignment improves, both locally, but also globally when critical edges causing cascading spillback get fixed, which would even improve congestion on edges with increased traffic.
	
	With time dependency, there is less of a reason to assume global improvements in the same way.
	After all, the assignments here are not able to actually change when travelers start their journey, so we can only see improvements for edges with already reduced traffic or edges, where incoming traffic is rerouted in a way that staggers arrivals better.
	But even the selfish choices will result in a slightly more even temporal distribution of traffic, at least for assignments that are aware of time, since the congestion at times with a lot of traffic encourages use of alternative paths.
	And better travel times when there is little traffic can incentivize other travelers to move to routes using the edge then.
	Like this, traffic on an edge can stay similar, but time-based effects can be improved.
	
\begin{figure}
		\centering
		\includegraphics[scale=0.65]{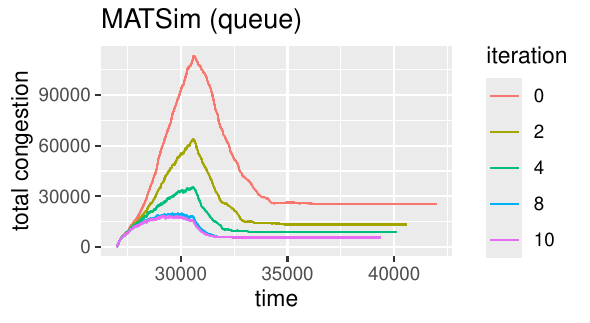}
		\includegraphics[scale=0.65]{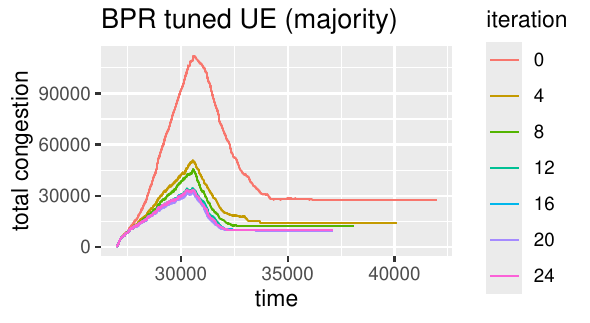}
		\caption{Sum of congestion experienced by the most recent vehicle leaving each edge in MATSim for different iterations of the queue and BPR user equilibrium majority paths assignments.}
		\label{fig:time_based_congestion_queue}
	\end{figure}

	For time-based effects, we can attempt to consider MATSim congestion and compare it between assignments.
	Since MATSim does not provide actual travel time or congestion data per edge, we need to approximate network congestion by taking the congestion experienced by the most recent vehicle leaving each edge and summing that up over all edges to determine how congested the network is.
	Note that this leaves lingering congestion for edges, where the last leaving traveler experienced congestion, even if now a hypothetical new traveler would no longer experience congestion there.
	Figure~\ref{fig:time_based_congestion_queue} shows a comparison of how this network congestion develops over time for different iterations of the queue and BPR user equilibrium majority paths assignments.
	We can see that overall congestion reduces a lot toward the later iterations, which is a result of different factors, including the better distribution of traffic between edges and potentially also spillback reductions.
	But for the time aware queue assignments, there also is a change from the initial congestion peak to a better distribution of congestion over time from the early to the later iterations, which does not exist for the BPR-based assignments that cannot consider any time-based effects.
	
	This suggests that simulation-based effects could well explain the negative correlation seen with some comparisons of assignments.
	But we cannot definitively see whether this is more due to time dependency or spillback based effects, or whether it is even fully possible to separate these simulation-based effects for MATSim.
	As such, further research into which aspects of the simulation are the most influential when considering differences in evaluation from MATSim to the function based BPR is still required.
       
\section{Conclusion}
\label{sec:conclusion}

In this paper, we evaluated how the BPR model compares to the MATSim model.
Function-based models like BPR have the clear advantage that they are easier to evaluate and easier to optimize for.
In contrast to this, simulation-based models like MATSim are arguably more realistic as they account for aspects of time and spillback of congestion to surrounding edges.
It is thus to be expected that, for a given traffic assignment, BPR and MATSim predict different overall travel times.
Although our experiments confirm that there are differences, they also support BPR as a good model choice, when using a simulation like MATSim is not viable.
Specifically, for each of the considered algorithms that compute traffic assignments by iterative improvement, the BPR cost is very strongly correlated with the MATSim cost.
This suggests that using BPR can serve as a reasonable proxy for guiding an algorithm towards a good traffic assignment.
However, when comparing traffic assignments computed by different approaches, BPR and MATSim might disagree.
But even for these cases of disagreement, our more detailed evaluation shows that this cannot be fixed by using a different time-independent function; supporting that the BPR function is a good choice for the function-based approach.

An interesting open question is whether the cases of disagreement between BPR and MATSim mainly come from time-dependence or from congestion spillback.
Our experiments provide arguments for both, but it is unclear how strong the different effects are.
We believe that pursuing this open question is not only highly relevant for the practical purpose of better understanding different traffic models, but can also lead to new and interesting algorithmic questions.
To be more specific, we suggest the following approach to study time-dependence and congestion spillback separately.
Concerning time-dependence, we already mentioned in the introduction that there is a lot of (mostly theoretical) work on time-dependence.
Although optimization problems involving time are often hard, evaluating a given traffic assignment with a BPR-like function that depends on time seems viable.
More interestingly, we are not aware of a BPR-style approach that tries to account for congestion spillback.
We believe that it is possible to model spillback effects without switching to a simulation-based model.
This has the potential to yield traffic models that are algorithmically more tractable than time-dependent settings, while getting closer to simulations like MATSim in terms of realism.

	\bibliography{references}
	
\end{document}